\documentclass{article}

\usepackage{arxiv26_flash_retrieve}

\begin{document}

\title{\sys: Ultrafast and High-Throughput Sparse Retrieval using GPU Acceleration}

\author{%
  Sean MacAvaney \\
  University of Glasgow\\
  Glasgow, Scotland\\
  \texttt{first.last@glasgow.ac.uk} \\
  \And
  Maik Fr\"obe \\
  Bauhaus-Universität Weimar\\
  Weimar, Germany\\
  \texttt{first.last@uni-weimar.de}
  \And
  Ferdinand Schlatt \\
  Seltz\\
  San Francisco, USA\\
\texttt{first@seltz.ai}
  \AND
  Antonio Mallia \\
  Seltz\\
  San Francisco, USA\\
\texttt{first@seltz.ai}
  \And
  Benno Stein \\
  Bauhaus-Universität Weimar\\
  Weimar, Germany\\
  \texttt{first.last@uni-weimar.de}
  \And
  Nicola Tonellotto \\
  University of Pisa\\
  Pisa, Italy\\
  \texttt{first.last@unipi.it}
}

\maketitle

\begin{abstract}
We introduce \sys{}, an exact top-$k$ sparse retrieval engine that adapts efficient query processing techniques for use on GPUs. \sys{} combines (1)~dynamic block-max pruning, (2)~shared-memory score accumulation, and (3)~a global top-$k$ threshold shared across parallel workers. Experiments show that it can perform BM25 retrieval over MS~MARCO at 39~$\mu$s/query on a single consumer-grade GPU ($14\times$ faster than the strongest exact baseline), achieving a throughput of nearly 150k queries/s when queries are batched. We find that it supports other sparse representations (including SPLADE-v3, at 78~$\mu$s/query), runs on a variety of GPU architectures and multi-GPU environments, and scales to collections that exceed available GPU memory (64~$\mu$s/query over 134M MS~MARCO~v2 passages, with 1.7\,GB of postings offloaded to host memory). Altogether, \sys{} provides faster retrieval results to end users, can handle the deluge of queries issued by agents, and may enable new applications that need top-$k$ sparse dot products.

\vspace{-0.2em}
\begin{center}
\url{https://github.com/seanmacavaney/flash-retr}
\end{center}
\end{abstract}
\vspace{-1.5em}

\section{Introduction}

Search engines are central tools for information access, used both directly by users and increasingly by their AI agents~\cite{10.1371/journal.pone.0360157}. Many search systems operate over sparse representations, such as those from lexical analysis using models like BM25~\cite{DBLP:conf/trec/RobertsonWJHG94} or those from learned models like SPLADE~\cite{DBLP:conf/sigir/FormalPC21}. Retrieval for these systems typically operates over inverted index structures, which map terms to the documents they appear in~\cite{DBLP:journals/ftir/TonellottoMO18}. Several techniques execute queries over sparse indexes, including BlockMaxWAND~\cite{DBLP:conf/sigir/DingS11}, BMP~\cite{DBLP:conf/sigir/MalliaST24}, SEISMIC~\cite{DBLP:conf/sigir/BruchNRV24}, and LSP~\cite{DBLP:conf/sigir/CarlsonXSY26}. With only a few exceptions (see Section~\ref{sec:back:gpu-retr}), query execution methods have focused on a general-purpose CPU compute environment.

In this article, we adapt efficient query execution techniques to GPUs through \sys{}, a new GPU-accelerated engine for exact sparse retrieval. It introduces two retrieval algorithms that operate on a block-inverted index. \textsc{FlashScan} exhaustively scores the collection in parallel while maintaining a global threshold to filter which results are published to global memory. It is faster than all exact baselines we explored, but saturates on small GPUs, on large collections, and when many queries run in parallel. \textsc{FlashBlockMax} overcomes these limitations with a dynamic pruning strategy inspired by BMP~\cite{DBLP:conf/sigir/MalliaST24} that first computes score upper bounds for index blocks and then processes only the blocks that can still contribute to the top-$k$ results. By construction, \scan{} and \bm{} both guarantee exact top-$k$ results.

\begin{figure}
\centering
\includegraphics[width=0.8\linewidth]{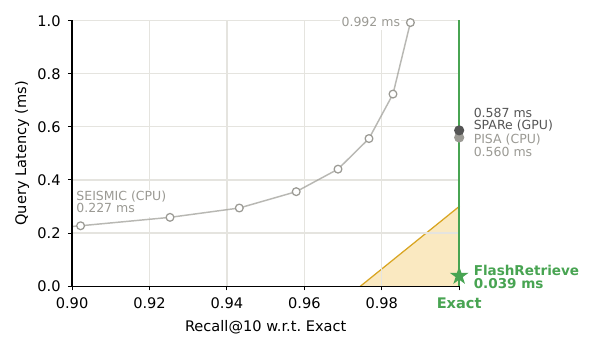}
\vspace{-1em}
\caption{Single-query latency for BM25 retrieval over MS~MARCO on CPU (light gray) and a consumer-grade GPU (dark gray), for approximate and exact state-of-the-art query processing algorithms (SEISMIC, PISA, SPARe) and \sys{}.}
\label{fig:teaser}
\end{figure}

Experiments on \sys{} show that the algorithms are extremely fast while still guaranteeing exact top-$k$ results.%
\footnote{Barring tied ranking scores~\cite{DBLP:conf/sigir/LinY19} and floating point accumulation errors~\cite{DBLP:journals/csur/Goldberg91} that are well-understood limitations.}
For example, it can retrieve with only 39~$\mu$s/query single-query latency for BM25 retrieval over 8.8M MS~MARCO passages on a consumer-grade GPU (shown in Figure~\ref{fig:teaser} as '$\star$' bottom right), with a batched throughput of approximately 150k queries/s. The latency improvements represent a 14\text{--}15$\times$ speedup over the strongest exact CPU- and GPU-based query execution methods, showing a substantial gain over the current state of the art.

A drawback of \sys{} compared to existing CPU-only query execution methods is its dependence on a hardware accelerator, especially given the current demand for high-end GPUs for large language model (LLM) inference. However, we show that \sys{} performs well even on mid- and low-tier GPUs, suggesting it can leverage existing hardware less affected by LLM-induced demand and extend the useful lifetime of older GPUs that might otherwise be retired. To further relax hardware requirements, we show that the index's postings can be offloaded to host memory, reducing the need for high-memory GPUs, though this increases latency due to limited PCIe bandwidth. We leave host memory access optimization as a promising direction for future work.

In summary, we introduce \sys{} and present empirical efficiency evaluations. Although we focus on search engines, we also envision use-cases in other applications that need top-$k$ results over sparse matrix multiplication, such as sparse recommendation systems~\cite{DBLP:conf/www/VancuraSAP26} or sparse attention mechanisms~\cite{DBLP:conf/iclr/KitaevKL20} over long sequences. We leave exploration in these directions for future work.

\section{Background and Related Work}

We start with a historical perspective that motivates us to revisit inverted indexes on GPUs, to then review background on sparse representations, GPU-accelerated retrieval, and GPU programming.

\subsection{Historical Perspective on Revisiting GPU-Based Inverted Indexes}

Research on efficient retrieval algorithms has historically focused on different document and query representations for CPUs and GPUs. On CPUs, inverted index structures are widely adopted, particularly for retrieval over lexical representations~\cite{DBLP:journals/csur/ZobelM06}, whereas on GPUs, the focus has largely been on (approximate) nearest neighbor search over dense embeddings~\cite{DBLP:journals/tbd/JohnsonDJ21}. Graph-based approaches, such as HNSW~\cite{DBLP:journals/pami/MalkovY20}, are highly efficient for retrieval over dense representations on both CPUs and GPUs. Learned sparse representations made it possible to achieve the effectiveness of dense embeddings while still leveraging existing search infrastructure tailored to inverted indexes~\cite{DBLP:conf/sigir/FormalPC21}. Early efficiency-oriented experiments, such as those at the Big ANN competition~\cite{DBLP:conf/nips/SimhadriADBILWL25}, indicated that graph-based approaches were more efficient for learned sparse retrieval than existing inverted index-based approaches. Later, SEISMIC~\cite{DBLP:conf/sigir/BruchNRV24} demonstrated that inverted indexes can outperform graph-based approaches for learned sparse retrieval on CPUs. This shift in the relative efficiency of inverted indexes and graph-based approaches on CPUs motivates us to revisit inverted index processing for (learned) sparse retrieval on GPUs.

Revisiting inverted index processing on GPUs can substantially benefit from recent progress in AI-assisted programming. Developing efficient inverted indexes for GPUs requires specialized expertise in information retrieval and GPU programming. Given that modern AI-assistance can substantially help with diagnosing, fixing, and improving implementations, modifying and improving inverted indexes on GPUs becomes practically feasible to a wider audience which also motivates our work to revisit inverted indexes on GPUs.

\subsection{Sparse Representations}

Information retrieval systems have long relied on sparse representations to perform search. Here, we consider a sparse representation to be one in which user's queries and the documents they search in are each represented as a vector over a large vocabulary (e.g., terms), with most dimensions set to zero. The early Cranfield experiments used sparse ``index terms'' that humans assigned to each document, which users could search for~\cite{cleverdon1967cranfield}. Manual indexing was soon replaced by automatic lexical analysis, which involves splitting queries and documents into tokens, performing pre-processing steps (like stemming), and ranking based on statistics such as term frequency and inverse document frequency~\cite{sparck1972statistical}. The weights assigned to each token are typically called \textit{impacts}. Natural language patterns mean these representations are typically very sparse~\cite{heaps1978information}. Relevance models based on these signals, such as BM25~\cite{DBLP:conf/trec/RobertsonWJHG94}, are still competitive today~\cite{DBLP:journals/corr/abs-2104-08663}.

More recently, neural networks enabled the construction of sparse representations based on learned signals rather than heuristics~\cite{DBLP:conf/cikm/ZamaniDCLK18}. These representations can estimate the importance of terms in a document~\cite{DBLP:conf/sigir/DaiC20}, overcome query-document lexical mismatches~\cite{DBLP:conf/sigir/MacAvaneyN0TGF20b}, cross modality boundaries~\cite{DBLP:conf/ecir/NguyenHYR24}, and map to non-lexical units like entities~\cite{DBLP:conf/emnlp/NguyenCMM0Y24}. Dense retrieval models are increasingly being projected into sparse ones~\cite{DBLP:conf/sigir/FormalCDL24}, to gain the interpretability and efficient inverted-index retrieval of sparse representations (which we discuss next).

\subsection{Efficient Sparse Retrieval}

A key benefit of sparse representations is that they enable efficient retrieval. In the simplest case, when queries and documents have no overlapping (non-zero) terms, documents can be skipped entirely. This is facilitated through the inverted index data structure, which maps terms to \textit{posting lists} of the documents that contain the term, along with their weights~\cite{DBLP:journals/csur/ZobelM06}.

Numerous strategies for traversing an inverted index exist. Broadly speaking, they can be categorized into \textit{term-at-a-time} (TAAT) methods, which read each query term's posting list and add its contributions to an accumulator for each document; \textit{document-at-a-time} (DAAT) methods, which traverse all of the query's posting lists in parallel and fully score one document before moving to the next~\cite{DBLP:journals/ipm/TurtleF95}; and \textit{score-at-a-time} (SAAT) methods, which process postings from all query terms in decreasing order of their impact, allowing processing to stop early once the remaining postings are unlikely to change the top-$k$~\cite{DBLP:conf/sigir/AnhM06}. Dynamic pruning methods, such as MaxScore~\cite{DBLP:journals/ipm/TurtleF95}, BlockMaxWAND~\cite{DBLP:conf/sigir/DingS11}, and BMP~\cite{DBLP:conf/sigir/MalliaST24}, further speed up processing by determining which documents cannot contribute to the top-$k$ results and can therefore be safely skipped while still guaranteeing exact results. \citet{DBLP:journals/ftir/TonellottoMO18} provide more detail about these query processing methods.

For learned sparse representations, the term distributions differ that of lexical representations, making it difficult to transfer existing query processing methods to learned sparse representations~\cite{DBLP:journals/tois/MackenzieTL23}. To overcome this issue, several recent works have focused on performing \textit{approximate} top-$k$ sparse retrieval. The key methods here are static pruning of documents~\cite{DBLP:conf/sigir/LassanceLDCT23}, dropping low-weight query terms~\cite{DBLP:conf/sigir/LassanceC22}, early termination~\cite{DBLP:journals/tois/MackenziePM22}, and clustering~\cite{DBLP:conf/sigir/BruchNRV24}. These methods are used in various combinations in engines like SEISMIC~\cite{DBLP:conf/sigir/BruchNRV24} and approximate versions of BMP~\cite{DBLP:conf/sigir/MalliaST24}. These all come with a cost to retrieval effectiveness, so in this work, we focus on methods that ensure exact top-$k$ retrieval.

\subsection{GPU-Accelerated Sparse Retrieval}\label{sec:back:gpu-retr}

Several prior works have explored GPU acceleration for inverted index processing. The earliest efforts to build a complete query execution engine were from \citet{DBLP:conf/www/DingHYS08,DBLP:conf/www/DingHYS09}, who swapped posting lists from system memory to GPU on demand to execute conjunctive and disjunctive queries. Although they reportedly made several attempts to accelerate processing, they found brute-force, term-at-a-time processing over precomputed impacts to be fastest for disjunctive query execution. In this work, we focus exclusively on disjunctive queries (which are necessary to fully support learned sparse models) and leverage precomputed impacts, but we can greatly improve results compared to brute-force searching by using block-level and per-kernel pruning. \citet{DBLP:conf/ica3pp/HuangRZSZWL17} later successfully applied BlockMaxWAND on GPU, though throughput was still limited by the need to swap posting lists from GPU memory. More recently, \citet{DBLP:conf/ecir/AlmeidaM24} applied cuSPARSE-based sparse matrix multiplication to GPU-resident indexes (both in a document-oriented forward index and a term-oriented inverted index), and \citet{DBLP:journals/corr/abs-2606-26441} applied a similar brute-force search. To the best of our knowledge, no prior work has combined block-level and per-kernel pruning for disjunctive retrieval over GPU-resident inverted indexes.

Beyond efforts to conduct full sparse retrieval on the GPU, some works have focused on specific elements of inverted index processing, such as posting list decompression~\cite{DBLP:conf/cikm/MalliaSSZ19} and top-$k$ partitioning~\cite{DBLP:conf/sigmod/ShanbhagPM18}. We focus on building a complete sparse retrieval engine, rather than focusing on the individual components of one.

\subsection{GPU Programming Model}

We now provide an overview of the GPU programming model, which informs many of the design decisions in \sys{}. We focus on NVIDIA's CUDA (Compute Unified Device Architecture), though other GPUs share most of the same elements.

In CUDA, a \emph{kernel} executes on the GPU as a grid of \emph{thread blocks}. Each block runs on one \emph{streaming multiprocessor} , which can execute multiple blocks concurrently subject to resource limits. Within a block, threads are organized into \emph{warps} of 32 threads, which typically operate in lockstep. The streaming multiprocessor switches operation between warps while they wait for memory operations to complete. To process a document collection, threads can cooperate on reading postings, accumulating document scores, and selecting the top-$k$ results.

The GPU provides \emph{global memory} (usually gigabytes), accessible by all threads, and fast but limited on-chip \emph{shared memory} (typically around 100\,KB, and up to 228\,KB on newer datacenter-class GPUs), accessible by threads within the same block.\footnote{The difference is substantial: shared memory latency can be roughly 100$\times$ lower than that of uncached global memory~\cite{harris2013sharedmemory}.} Threads within a block can synchronize to coordinate accesses to shared data. For a sufficiently small collection, a single thread block can keep all document score accumulators in shared memory while reading postings from global memory. Larger collections require distributing the work across multiple thread blocks or storing intermediate scores in global memory (which is what previous GPU retrieval engine implementations do). Shared memory is allocated per block from a fixed capacity on each streaming multiprocessor, so larger allocations can reduce the number of blocks that execute concurrently.

\section{\sys}

\sys{} is a GPU-accelerated engine for sparse top-$k$ retrieval. Its core method is called \textsc{ParallelScoreRange}, which scores a contiguous range of document identifiers in parallel and publishes candidates that satisfy a global threshold $\theta$ to global memory. Two retrieval algorithms exploit this method. \scan{} processes the entire collection, while \bm{} uses a separate block-max index of block-level score upper bounds to prioritize document ranges and skip those that cannot contribute to the final top-$k$ results.

Both algorithms use shared-memory score accumulators and threshold-based candidate publication but differ in the number of documents they score. \scan{} scales linearly with respect to the collection size and incurs low scheduling overhead once the GPU is at capacity in terms of streaming multiprocessor allocation or memory bandwidth. \bm{} requires additional index storage and upper bound computations, but can reduce document scoring when its bounds are tight.

We first describe the scoring model and index organization (Section~\ref{sec:index}),
then present \textsc{ParallelScoreRange} (Section~\ref{sec:parallel}) and the two retrieval
algorithms (Sections~\ref{sec:scan2}~and~\ref{sec:bm2}).

\subsection{Scoring Model and Index Organization} \label{sec:index}

For a query $Q=\{(q,w_q)\}$, where $q$ is a query term and $w_q$ is the weight assigned to that term in the query's sparse representation, the score $s(Q,d)$ of a document whose identifier, or docid, is denoted with $d$ is
\begin{equation}
    s(Q,d) = \sum_{(q,w_q) \in Q} w_q c_{q,d},
\end{equation}
where $c_{q,d}$ is the stored impact of the term $q$ in the document with docid $d$. We assume non-negative query weights and document impacts. The retrieval task is to return the $k$ highest scoring documents in a document collection.

The document collection is partitioned into \emph{tiles}, each covering $2^{16}$, i.e., 65,536, consecutive docids. Every range passed to \textsc{ParallelScoreRange} lies entirely within one tile. This organization allows docids within a tile to be represented as 16-bit unsigned offsets, i.e., 2 bytes. The tile containing docid $d$ has tile identifier $\lfloor d/2^{16} \rfloor$.

\subsubsection*{Posting Encodings}

\begin{figure}
\centering
\includegraphics[width=0.9\linewidth]{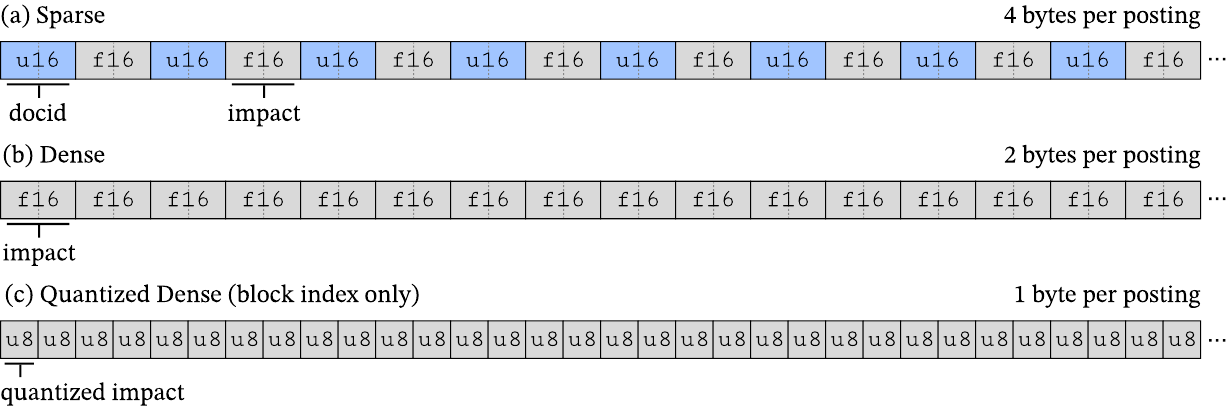}
\caption{Posting encodings used by \sys{}. \texttt{u16} denotes a 16-bit unsigned integer, \texttt{f16} is a 16-bit floating point value, and \texttt{u8} is an 8-bit unsigned integer.}
\label{fig:postings}
\end{figure}

\sys{} supports three posting encodings, illustrated in Figure~\ref{fig:postings}.

The \emph{sparse encoding} stores postings in docid order. Each posting consists of a 16-bit tile-local document offset and 16-bit floating-point impact. A thread loads a 64-bit word containing two postings, so a warp of 32 threads can load 64 postings per iteration.

The \emph{dense encoding} stores one 16-bit floating-point impact per document position. The position identifies the document, and a zero value denotes an absent posting. A thread loads four impacts per 64-bit word, allowing a warp to load 128 document positions with impact per iteration.

The \emph{quantized dense encoding} stores one 8-bit quantized impact per position, allowing a warp to load 256 document positions per iteration. This encoding is used only for the block-max index. Its encoding rules conservatively overestimate each quantized block-max score, as required by Section~\ref{sec:bm2}.

For a tile containing $T$ document positions and $n$ non-zero postings for a term, the sparse payload occupies $4n$ bytes, whereas the dense payload occupies $2T$ bytes. Ignoring metadata, dense storage is therefore smaller when $n > T/2$. For a quantized dense storage, this corresponds to $n > T/4$. The indexer selects the encoding using these occupancy thresholds. The retriever uses the same rules to determine which encoding is used.

\subsubsection*{Range Access}

Both dense encodings support direct access to the beginning of a scoring range: the first impact is located using the docid's offset within its tile.

For sparse postings, \sys{} stores skip pointers that locate the first posting at or after selected docid boundaries. For a posting list containing $n \geq 64$ postings, the tile's docid interval is divided into
\begin{equation}
    g = 2^{\left\lceil \log_2(n/32)\right\rceil}
\end{equation}
equal-width groups. This gives at most 32 postings per group on average. A scoring operation starts from the pointer associated with its first docid and filters any preceding postings. The average occupancy encourages short initial scans. Posting lists with fewer than 64 postings omit skip pointers because one warp can inspect the whole list in one iteration. During decoding, postings outside the target docid range and/or with zero impact are ignored.

\subsection{\textsc{ParallelScoreRange}}\label{sec:parallel}

\textsc{ParallelScoreRange} scores a contiguous docid range $[d_s,d_e]$ using one GPU thread block. It first accumulates document scores in shared memory, then writes docid--score pairs whose scores satisfy a global
threshold $\theta$ to a global candidate buffer $C$. We refer to this operation as \textit{candidate publishing}, since it makes those results available to other thread blocks and the host. Algorithm~\ref{alg:main} summarizes these two stages.

\begin{algorithm}[t]
\caption{\textsc{ParallelScoreRange}: one GPU thread block
scores documents $[d_s,d_e]$ for query $Q$.}
\label{alg:main}
\begin{algorithmic}[1]
\Require Query $Q$; postings $P$; range $[d_s,d_e]$;
         result size $k$.
\Require Global threshold $\theta$; histogram $H$;
         candidate buffer $C$.
\State $D \gets d_e-d_s+1$
\State $S[0,\ldots,D-1] \gets 0$ \Comment{shared memory}
\ForAll{$(q, w_q) \in Q$ \textbf{in parallel}}
    \ForAll{$(d,c)\in P_q$ with $d_s\leq d\leq d_e$ and $c>0$ \textbf{in parallel}}
        \State \textsc{AtomicAdd}$(S[d-d_s],w_qc)$
    \EndFor
\EndFor
\State $\tau \gets
       \textsc{SafeHistogramThreshold}(S,H,k)$
\State \textsc{AtomicMax}$(\theta,\tau)$
\State $\hat{\theta}\gets\theta$
\State $R\gets\textsc{Compact}\bigl(
       \{(d,S[d-d_s]) :  d_s \leq d \leq d_e, S[d-d_s]\geq\hat{\theta}\}\bigr)$
\State \textsc{PublishCandidates}$(C,R,k)$
\end{algorithmic}
\end{algorithm}

Let $D=d_e - d_s + 1$ be the number of docids in the range. The thread block allocates a shared-memory accumulator $S$ with one 32-bit floating point entry per document.
The shared-memory array $S$ stores one score per docid
in the range, with $S[d-d_s]$ being the score of the document with docid $d$.
The range size is chosen to fit the accumulator and the kernel's other shared-memory data structures.\footnote{The range size is limited by the shared memory available to one thread block, which is architecture-dependent. A range of $2^{14}$ documents needs about 98\,KB, which Ampere and newer GPUs provide; Turing GPUs allow 64\,KB per block and Pascal GPUs 48\,KB, so their ranges are $2^{13}$ and $2^{12}$ documents.}

\subsubsection*{Score Accumulation}
The thread block initializes $S$ to zero and processes the query terms in parallel. For each retained posting $(d,c)$, it adds $w_qc$ to $S[d-d_s]$. Concurrent contributions to the same document must be atomic, i.e., without lost updates.
After all contributions have been accumulated, a block-wide
synchronization makes the completed scores available to
the publication stage.

Document impacts are stored as 16-bit floating point values and converted to 32-bit floating point values for score accumulation to reduce posting storage while retaining 32-bit accumulators. In our testing, we found no cases where this resulted in a non-exact top-$k$ result, though we acknowledge that it could for impacts in certain ranges (just as it could be possible for any floating-point precision).

\subsubsection*{Top-$k$ Thresholding and Publishing}

After score accumulation, \sys{} writes qualifying docid--score pairs to a per-query candidate buffer $C$. The global threshold $\theta$, initially zero, determines which scores qualify. Raising this threshold reduces global-memory writes and the number of candidates considered during final top-$k$ selection.

Each thread block contributes qualifying scores to a global per-query histogram $H$. The histogram partitions the score range into bins (by default, 2048 bins), bounded by the maximum possible score for the query. This allows \sys{} to estimate the $k$-th highest score without performing any sorting: a shared histogram can be built for a thread block using only atomic accumulations in a single pass over the scores, and this histogram can be published to a global histogram in constant time. \textsc{SafeHistogramThreshold} returns the lower edge $\tau$ of the bin containing that score. If fewer than $k$ scores are available, it returns 0. The global threshold is atomically updated with the max between its current value and histogram estimate $\tau$.
The histogram estimate does not exceed the $k$-th highest recorded score, which itself cannot exceed the collection's $k$-th highest score. 

After updating the global threshold $\theta$, each thread block reads a local snapshot $\hat{\theta}$ and uses it throughout candidate compaction. Other thread blocks may continue to raise $\theta$ during this step. An older snapshot can retain additional candidates, but cannot exclude a required result.

\textsc{Compact} collects the range's docid--score pairs with scores at least $\hat{\theta}$ into a contiguous sequence. \textsc{PublishCandidates} appends this sequence to $C$. When $C$ lacks space, publication pauses while its contents
are reduced to their exact top-$k$, resolving cutoff ties
arbitrarily. Publication then resumes. After scoring finishes, final selection and sorting return up to $k$ docids from $C$. Using a sufficiently large candidate buffer $C$ ($2^{16}$ by default) makes compaction rare while not requiring much memory per query.

\subsection{\scan}\label{sec:scan2}

\begin{figure}[t]
    \centering
    \includegraphics[width=0.85\linewidth]{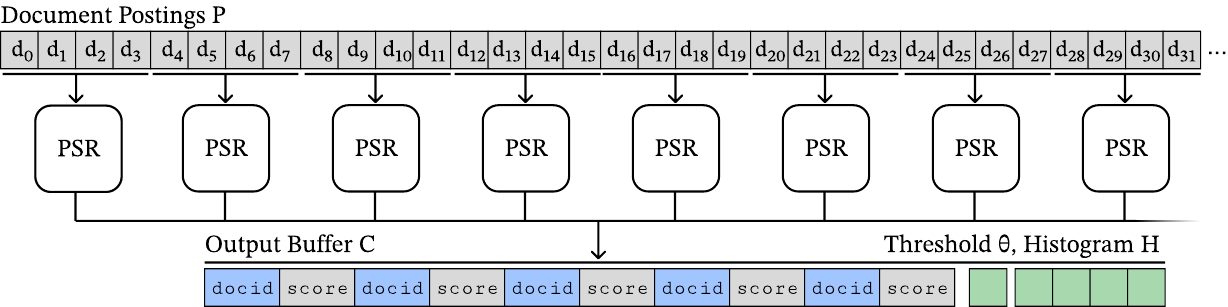}
    \caption{\scan{} applies \textsc{ParallelScoreRange} (PSR) to disjoint document ranges covering the collection. GPU thread blocks share a threshold $\theta$ that limits publication to candidate buffer $C$.} \label{fig:scan}
\end{figure}

\scan{} simply partitions the collection into disjoint scoring ranges and invokes \textsc{ParallelScoreRange} for each range, as visualized in Figure~\ref{fig:scan}. Range boundaries respect tile boundaries, allowing each invocation to access postings from a single tile. The GPU schedules the resulting thread blocks across its available execution resources.

All thread blocks share the threshold and candidate buffer. Every document range is scored: thresholding reduces candidate publication and final selection, rather than eliminating document ranges. Its runtime grows with the query-relevant posting work once available GPU resources are saturated.

\subsection{\bm{}}\label{sec:bm2}

\begin{figure}[t]
    \centering
    \includegraphics[width=\linewidth]{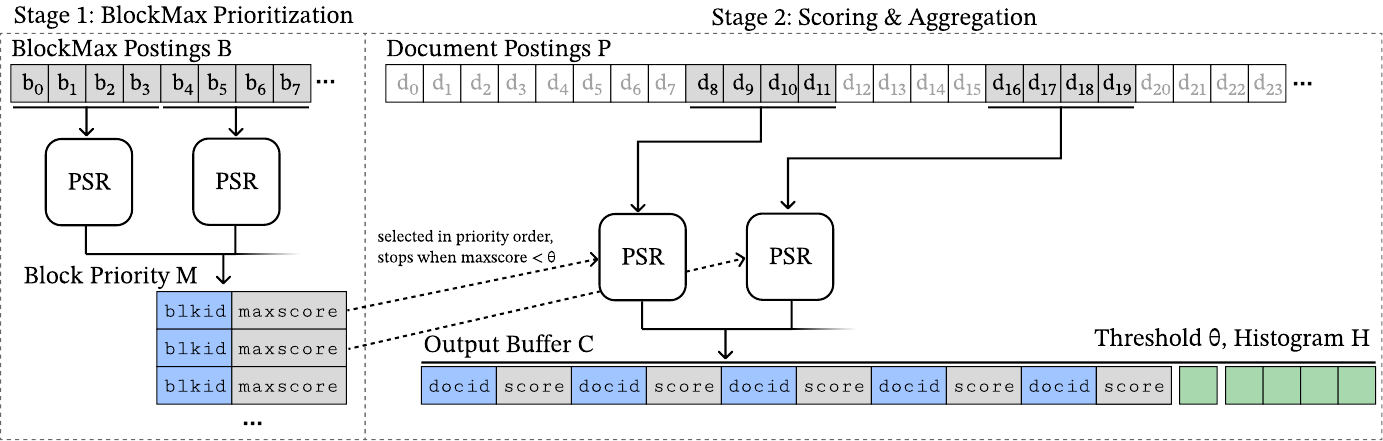}
    \caption{\bm{} first evaluates the block-max index $B$ to construct a priority list $M$ of document blocks. It then scores document blocks while their bounds remain competitive with the global threshold $\theta$.} \label{fig:bm}
\end{figure}

\bm{} reduces document scoring by maintaining an upper bound for each document block, as visualized in Figure~\ref{fig:bm}. For term $q$ and document block $b$, define
\begin{equation}
    m_{q,b}=\max_{d\in b}c_{q,d}.
\end{equation}
For non-negative query weights, the block score bound is
\begin{equation}
    U_b(Q)=\sum_{q\in Q}w_qm_{q,b}.
    \label{eq:block-bound}
\end{equation}
Every document $d\in b$ satisfies $s(Q,d)\leq U_b(Q)$.

The block-max index $B$ stores these per-term maxima, treating document blocks as the items to be scored. In doing so, \textsc{ParallelScoreRange} can evaluate query-dependent block bounds using the same posting-processing strategy as document scoring.

The first stage evaluates the block-max index and constructs a priority list $M$ from the resulting bounds. Blocks with larger bounds receive higher priority, with the aim of finding high-scoring documents early and raising the global threshold $\theta$. The priority construction must preserve every block that could contain a document required by the final result.

The second stage processes document blocks according to $M$. Before scoring a block, the algorithm compares its bound with the current global threshold $\theta$. A block can be skipped when
\begin{equation}
    U_b(Q)<\theta,
\end{equation}
because none of its documents can reach the threshold. Blocks that remain competitive are scored using \textsc{ParallelScoreRange}, which publishes candidates and contributes further threshold updates. Processing can terminate when every unprocessed block has a bound below $\theta$ and all previously scheduled scoring work has completed.

Correctness follows from two properties: candidate filtering uses a safe score threshold, and every skipped block has a valid upper bound below that threshold. Consequently, neither operation removes a document required by the final top-$k$ result.
The benefit depends on bound tightness and the rate at which competitive document scores are discovered. Loose bounds can require scoring much of the collection, while tight bounds can eliminate substantial posting work. The additional index storage and priority-construction cost therefore create a workload-dependent tradeoff with \scan{}.

\subsection{Implementation Details}

In this section, we cover several additional implementation details about \sys{}.

First, to help ensure meaningful block-max values, we apply recursive graph bisection~\cite{DBLP:conf/kdd/DhulipalaKKOPS16,DBLP:conf/sigir/MackenziePM21} to reorder the documents within each tile. We found that this process adds only about one second per tile when indexing. A simple array maps docids back to the original order once the final top-$k$ results are selected.

Second, when the index exceeds the available GPU memory, we allow the main posting lists to overflow into host (system) memory. We place postings on the GPU tile by tile, starting from the first, for as many tiles as fit. We pin the remaining postings to page-locked system memory, which the GPU can access over the PCIe bus.

Third, \sys{} can run across multiple GPUs by splitting the tiles among them. Each GPU receives a contiguous range of tiles holding roughly equal numbers of postings and runs \scan{} or \bm{} over its range independently, with its own threshold $\theta$ and candidate buffer. The host merges the final results across the devices at the end.

\section{Experimental Setup}

We conduct experiments to answer the following research questions:

\begin{enumerate}
\item[\bf RQ1] How does \sys{} compare with state-of-the-art engines?
\item[\bf RQ2] How well does \sys{} scale?
\item[\bf RQ3] How does \sys{}'s performance vary across GPU hardware?
\end{enumerate}

\textbf{Datasets.} We primarily test on MS MARCO~\cite{DBLP:conf/nips/NguyenRSGTMD16} (8.8M web passages) using the ``small'' version of the dev set (6,980 queries). For scalability, we also test on MS~MARCO~v2~\cite{DBLP:conf/trec/Craswell0YCL21} (138M web passages), using the associated dev1 query set (3,903 queries). We use ir-datasets to access and parse the datasets~\cite{DBLP:conf/sigir/MacAvaneyYFDCG21}.

\begin{table}[t]
\centering
\caption{Characteristics of the models on MS~MARCO (8.8M passages, 6,980 dev queries). Density: share of the
document--term matrix that is non-zero. Postings per query: average number of postings per query (across all its terms).}
\label{tab:model-stats}
\begin{tabular}{lrrr}
\toprule
 & BM25 & DeepImpact & SPLADE-v3 \\
\midrule
Vocabulary size & 1,345,701 & 3,514,099 & 28,636 \\
Postings & 346M & 628M & 1,480M \\
Terms per document & 39.1 & 71.1 & 167.4 \\
Density & 0.0029\% & 0.0020\% & 0.58\% \\
Terms per query & 3.3 & 4.2 & 24.5 \\
Postings per query & 0.39M & 3.98M & 10.19M \\
\bottomrule
\end{tabular}
\end{table}

\textbf{Models.} We evaluate on three models to test \sys{}'s resilience to sparse retrieval settings with various characteristics. First, we test BM25, using the PISA engine's~\cite{DBLP:conf/sigir/MalliaSMS19} default parameters ($k_1=0.9$ and $b=0.4$) and Porter2 stemmer, with impacts pre-computed using PISA's BM25 formula and Terrier stopwords removed from queries. Second, we test using DeepImpact~\cite{DBLP:conf/sigir/MalliaKST21}, an inference-free learned sparse model. Finally, we test SPLADE-v3~\cite{DBLP:journals/corr/abs-2403-06789}, which is far denser and expands both the query and document representations. The characteristics of the three models on MS~MARCO is given in Table~\ref{tab:model-stats}.

\textbf{Baselines.} For RQ1, we compare \sys{} against several competitive CPU- and GPU-based baselines, using their official released implementations. For other GPU-based engines, we compare against SPARe~\cite{DBLP:conf/ecir/AlmeidaM24} and GPUSparse~\cite{DBLP:journals/corr/abs-2606-26441}. We use both the \emph{term-oriented} (i.e., inverted index) and the \emph{doc-oriented} (i.e., forward index) versions of SPARe. We include the three GPUSparse variants:
\emph{whole}, which scores all documents into one buffer and selects with a single top-$k$ operation;
\emph{chunk}, which processes the collection sequentially in chunks of 131,072 documents and merges each chunk's top-$k$ into a running
top-$k$; and \emph{fused}, which additionally passes the selector only the documents in each chunk that
score at least the current $k$-th best score. These GPU baselines accumulate the scores of every posting in a buffer in global memory and then select the top-$k$ in a separate step; unlike \bm{}, they do not prune.

For exact CPU baselines, we evaluate PISA's~\cite{DBLP:conf/sigir/MalliaSMS19} implementation of both MaxScore~\cite{DBLP:journals/ipm/TurtleF95} and BlockMaxWAND~\cite{DBLP:conf/sigir/DingS11}. We also evaluate the exact version of BMP~\cite{DBLP:conf/sigir/MalliaST24}. For context, we compare with approximate CPU retrievers: approximate BMP~\cite{DBLP:conf/sigir/MalliaST24} (by varying $\alpha$) and SEISMIC~\cite{DBLP:conf/sigir/BruchNRV24} (by varying \texttt{query\_cut} and \texttt{heap\_factor}).

\textbf{Metrics.} Given that \sys{} performs exact top-$k$ retrieval, we focus on measuring the efficiency of the engine, rather than effectiveness. In all cases, we exclude the time to encode the query, since that cost is independent of the engine itself and would add noise to our measurements. We warm up each engine (three batches on GPU, 100 queries on CPU), then run the entire query set twice, keeping the faster of the two runs. We first measure query latency, running at one query at a time. For this measurement, we report both the mean latency and the 99th percentile latency (P99). To measure throughput, we process 32 queries simultaneously. For GPU jobs, this batches the 32 queries into a single kernel invocation, while for CPU jobs, it runs 32 concurrent queries on 32 threads. We report the overall queries executed per second (QPS) for throughput.

Unless otherwise stated, experiments retrieve the top $k=10$ documents and were conducted on a machine with a single NVIDIA RTX~4090 (24\,GB, PCIe~4.0 $\times$8) connected via PCIe 4.0, an AMD Ryzen~9 5950X CPU (16 cores, 32 threads) and 128\,GB of RAM, with NVIDIA driver 580 and CUDA~12.8 (PyTorch~2.8). CPU baselines were run on an identically configured machine.

\section{Results}

\subsection{How does \sys{} compare with state-of-the-art engines?}\label{sec:baselines}

\begin{table}[!b]
\centering
\caption{\sys{} compared to GPU and CPU baselines on MS~MARCO dev. GPU methods were executed on one NVIDIA RTX~4090;
CPU methods on an AMD Ryzen~9 5950X (32 threads). Mean and P99: per-query latency
at batch size 1 ($\mu$s; CPU methods on one thread). QPS: queries per second, for GPU methods at batch size 32,
for CPU methods over 32 threads.}
\label{tab:baselines}
\small
\setlength{\tabcolsep}{3pt}
\begin{tabular}{l rrr rrr rrr}
\toprule
& \multicolumn{3}{c}{BM25} & \multicolumn{3}{c}{DeepImpact} & \multicolumn{3}{c}{SPLADE-v3} \\
\cmidrule(lr){2-4} \cmidrule(lr){5-7} \cmidrule(lr){8-10}
Method & Mean$\downarrow$ & P99$\downarrow$ & QPS$\uparrow$ & Mean$\downarrow$ & P99$\downarrow$ & QPS$\uparrow$ & Mean$\downarrow$ & P99$\downarrow$ & QPS$\uparrow$ \\
\midrule
\multicolumn{10}{l}{\textit{\sys{}}} \\
\textsc{FlashScan} (ours) & 47 & 56 & 47{,}312 & 55 & 73 & 33{,}323 & 87 & \textbf{131} & 18{,}884 \\
\textsc{FlashBlockMax} (ours) & \textbf{39} & \textbf{47} & \textbf{149{,}956} & \textbf{43} & \textbf{55} & \textbf{110{,}132} & \textbf{78} & 133 & \textbf{63{,}272} \\
\midrule
\multicolumn{10}{l}{\textit{GPU Baselines}} \\
SPARe (term-oriented)  & 586 & 784 & 1{,}899 & 724 & 1{,}064 & 1{,}507 & 1{,}832 & 3{,}018 & 565 \\
SPARe (doc-oriented)   & 3{,}523 & 3{,}554 & 410 & 6{,}024 & 6{,}041 & 355 & 13{,}036 & 13{,}082 & 230 \\
GPUSparse (whole)      & 1{,}373 & 6{,}433 & 1{,}985 & 12{,}555 & 19{,}939 & 968 & 6{,}982 & 13{,}308 & 745 \\
GPUSparse (chunk)      & 10{,}590 & 10{,}798 & 2{,}772 & 16{,}189 & 23{,}945 & 1{,}319 & 11{,}952 & 17{,}431 & 1{,}730 \\
GPUSparse (fused)      & 16{,}145 & 22{,}709 & 1{,}682 & 22{,}152 & 30{,}370 & 1{,}107 & 18{,}050 & 23{,}961 & 1{,}366 \\
\midrule
\multicolumn{10}{l}{\textit{CPU Baselines}} \\
PISA (MaxScore)        & 560 & 3{,}542 & 32{,}783 & 6{,}566 & 45{,}831 & 2{,}800 & 35{,}587 & 128{,}105 & 551 \\
PISA (BMW)             & 632 & 4{,}299 & 28{,}754 & 3{,}077 & 25{,}306 & 6{,}068 & 94{,}401 & 468{,}690 & 165 \\
BMP                    & 577 & 3{,}055 & 4{,}907 & 799 & 4{,}431 & 3{,}148 & 6{,}339 & 33{,}098 & 395 \\
\midrule
\multicolumn{10}{l}{\textit{CPU Approx. Baselines}} \\
BMP ($\alpha$=0.95)    & 481 & 2{,}315 & 5{,}443 & 678 & 3{,}260 & 3{,}578 & 5{,}089 & 25{,}282 & 474 \\
BMP ($\alpha$=0.9)     & 439 & 1{,}846 & 5{,}879 & 638 & 2{,}584 & 3{,}925 & 4{,}421 & 19{,}597 & 559 \\
SEISMIC (99\%)         & 1{,}326 & 4{,}250 & 6{,}647 & 719 & 2{,}416 & 10{,}733 & 295 & 903 & 24{,}263 \\
SEISMIC (95\%)         & 351 & 1{,}475 & 24{,}741 & 339 & 1{,}186 & 24{,}062 & 157 & 502 & 46{,}262 \\
SEISMIC (90\%)         & 227 & 1{,}234 & 40{,}388 & 200 & 596 & 42{,}880 & 123 & 393 & 59{,}348 \\
\bottomrule
\end{tabular}
\end{table}

We begin by comparing \sys{} against the CPU- and GPU-based baselines on MS~MARCO (Table~\ref{tab:baselines}). \bm{} achieves the lowest mean latency and the highest batched throughput of all methods, even the approximate ones tuned for 90\% recall. Its mean latency is 14$\times$ lower than the strongest exact baseline on BM25, 17$\times$ on DeepImpact, and
23$\times$ on SPLADE-v3 (and still 1.6--5.8$\times$ lower than SEISMIC tuned for 90\% recall). Throughput improves by 4.6--37$\times$ over the exact baselines, and by 1.1--3.7$\times$ over the 90\% recall version of SEISMIC.

Its tail latency is also tight: across all three models, P99 is only 1.2--1.7$\times$ the mean. The CPU methods' cost varies by query, with P99 at 3--8$\times$ the mean. The GPU baselines score every posting, so their latency is also relatively flat (1.0--4.7$\times$), but their P99 is 16--550$\times$ higher than that of \bm{}.

\scan{} and \bm{} have similar latency, with \scan{} only around 10\,$\mu$s slower on average. Throughput is where they differ: \bm{} processes 3.2--3.4$\times$ more queries/s.

Among exact GPU methods, term-oriented SPARe is closest to \sys{}, both in methodology and in mean latency. To understand where \bm{}'s gains come from, we progressively add \sys{}'s features to SPARe (Table~\ref{tab:ablate}).\footnote{For the rest of our analysis, we focus only on BM25 and SPLADE-v3, as the two extreme cases: high sparsity with few query terms (BM25) and lower sparsity with more query terms (SPLADE-v3).} Simply fusing the kernels as CUDA implementations improves latency by 5.2--7.3$\times$ and throughput by 2.1--4.0$\times$. However, every element is needed to reach the final efficiency: latency improves with each additional feature, and per-range candidates and shared-memory accumulation each add a further 1.7--4.5$\times$ in throughput. Block-max prioritization is distinctive in that it mainly improves throughput (3.2--3.4$\times$) rather than latency (1.1--1.2$\times$). Interestingly, removing document reordering has minimal effect. This is because MS~MARCO's default document order already groups related passages: they were collected per query, so passages retrieved for the same query are stored consecutively. When the documents are shuffled, throughput drops (by 14\% on BM25 and 41\% on SPLADE-v3), and automatic reordering recovers much of the default order's efficiency.

In summary, \sys{} is the fastest exact retrieval method we evaluated by a wide margin, and \bm{} is faster than even approximate CPU retrieval tuned for 90\% recall, with consistently low tail latency. These gains come from combining all of \sys{}'s design elements, which work together to achieve low latency and high throughput.

\begin{table}[t]
\centering
\caption{MS~MARCO dev latency and throughput showing intermediate configurations between SPARe and \sys{}. Mean: per-query latency at batch size 1 ($\mu$s); QPS: queries per second at batch size 32. Without skip pointers, the start of each range in a sparse posting list is found by binary search. In brackets: speedup over SPARe.}
\label{tab:ablate}
\small
\setlength{\tabcolsep}{3.5pt}
\begin{tabular}{ll r@{\,}l r@{\,}l r@{\,}l r@{\,}l}
\toprule
 & & \multicolumn{4}{c}{BM25} & \multicolumn{4}{c}{SPLADE-v3} \\
\cmidrule(lr){3-6} \cmidrule(lr){7-10}
Configuration & Method & \multicolumn{2}{c}{Mean$\downarrow$} & \multicolumn{2}{c}{QPS$\uparrow$} & \multicolumn{2}{c}{Mean$\downarrow$} & \multicolumn{2}{c}{QPS$\uparrow$} \\
\midrule
term-oriented (PyTorch) & SPARe & 586 &  & 1{,}899 &  & 1{,}832 &  & 565 &  \\
\midrule
+ fused kernels &  & 113 & {\scriptsize(\phantom{0}5.2$\times$)} & 3{,}935 & {\scriptsize(\phantom{0}2.1$\times$)} & 253 & {\scriptsize(\phantom{0}7.3$\times$)} & 2{,}253 & {\scriptsize(\phantom{0}4.0$\times$)} \\
+ per-range candidates &  & 96 & {\scriptsize(\phantom{0}6.1$\times$)} & 17{,}788 & {\scriptsize(\phantom{0}9.4$\times$)} & 223 & {\scriptsize(\phantom{0}8.2$\times$)} & 5{,}522 & {\scriptsize(\phantom{0}9.8$\times$)} \\
\multicolumn{2}{l}{+ shared-memory accumulation} & 71 & {\scriptsize(\phantom{0}8.2$\times$)} & 29{,}947 & {\scriptsize(15.8$\times$)} & 124 & {\scriptsize(14.8$\times$)} & 14{,}413 & {\scriptsize(25.5$\times$)} \\
+ global threshold $\theta$ &  & 55 & {\scriptsize(10.6$\times$)} & 39{,}288 & {\scriptsize(20.7$\times$)} & 109 & {\scriptsize(16.9$\times$)} & 15{,}734 & {\scriptsize(27.8$\times$)} \\
\midrule
+ skip pointers & \scan{} & 47 & {\scriptsize(12.5$\times$)} & 47{,}312 & {\scriptsize(24.9$\times$)} & 87 & {\scriptsize(21.1$\times$)} & 18{,}884 & {\scriptsize(33.4$\times$)} \\
+ block-max prioritization & \bm{} & 39 & {\scriptsize(15.2$\times$)} & 149{,}956 & {\scriptsize(79.0$\times$)} & 78 & {\scriptsize(23.6$\times$)} & 63{,}272 & {\scriptsize(112$\times$)} \\
\midrule
$-$ document reordering &  & 38 & {\scriptsize(15.3$\times$)} & 144{,}606 & {\scriptsize(76.2$\times$)} & 73 & {\scriptsize(25.0$\times$)} & 65{,}809 & {\scriptsize(116$\times$)} \\
+ random document order &  & 40 & {\scriptsize(14.7$\times$)} & 124{,}702 & {\scriptsize(65.7$\times$)} & 86 & {\scriptsize(21.2$\times$)} & 39{,}130 & {\scriptsize(69.2$\times$)} \\
+ document reordering &  & 39 & {\scriptsize(15.1$\times$)} & 139{,}438 & {\scriptsize(73.4$\times$)} & 79 & {\scriptsize(23.2$\times$)} & 54{,}484 & {\scriptsize(96.4$\times$)} \\
\bottomrule
\end{tabular}
\end{table}

\subsection{How well does \sys{} scale?}

Section~\ref{sec:baselines} explored \sys{} in a single environment: a document corpus with 8.8M documents and a fixed top-$k=10$. In this section, we explore how well \sys{} scales.

\begin{figure}[t]
\centering
\includegraphics[width=\linewidth]{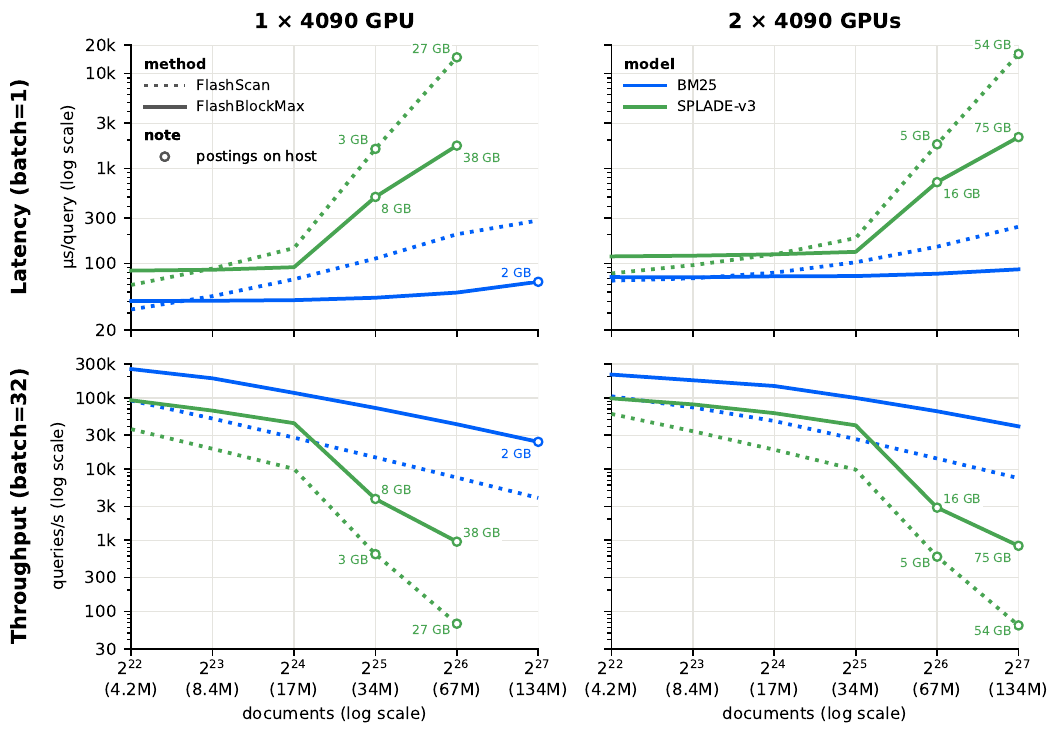}
\vspace{-3em}
\caption{Latency and throughput measurements of \sys{} using MS~MARCO~v2 dev1, varying corpus sizes when running on one or two RTX 4090 GPUs. Circle points indicate that postings are stored partially on the host memory, with the amount labelled next to each point.}
\label{fig:csize-4090}
\end{figure}

We start by testing the effect of collection size. Figure~\ref{fig:csize-4090} tests on progressively larger subsets of MS~MARCO~v2, increasing by powers of two from $2^{22}$ (4.2M) documents up to $2^{27}$ (134M; just short of the full corpus). In terms of latency, we see that at small collection sizes, \scan{} is faster than \bm{} with its lower fixed costs. This shifts by $2^{23}$ (8.4M) documents, when the pruning that \bm{} performs outweighs the overhead of block scoring. At $2^{27}$ documents on one RTX 4090 GPU, \bm{} retrieves over BM25 in only 64\,$\mu$s, even with 1.7\,GB of its postings in host memory, while \scan{} takes 283\,$\mu$s. In terms of throughput, \bm{} is consistently faster, even at small collection sizes.

\begin{table}[!b]
\centering
\caption{MS~MARCO dev mean latency ($\mu$s) on one RTX~4090 when varying the proportion of the postings kept in host memory.}
\label{tab:hostpost}
\small
\setlength{\tabcolsep}{4pt}
\begin{tabular}{ll r r@{\,}l r@{\,}l r@{\,}l r@{\,}l}
\toprule
 & & \multicolumn{9}{c}{Postings in host memory} \\
\cmidrule(lr){3-11}
Model & Method & 0\% & \multicolumn{2}{c}{25\%} & \multicolumn{2}{c}{50\%} & \multicolumn{2}{c}{75\%} & \multicolumn{2}{c}{100\%} \\
\midrule
BM25 & \scan{} & 47 & 73 & {\scriptsize(\phantom{0}1.55$\times$)} & 99 & {\scriptsize(\phantom{0}2.11$\times$)} & 125 & {\scriptsize(\phantom{0}2.66$\times$)} & 152 & {\scriptsize(\phantom{0}3.24$\times$)} \\
 & \bm{} & 39 & 47 & {\scriptsize(\phantom{0}1.22$\times$)} & 59 & {\scriptsize(\phantom{0}1.51$\times$)} & 70 & {\scriptsize(\phantom{0}1.81$\times$)} & 82 & {\scriptsize(\phantom{0}2.13$\times$)} \\
\midrule
SPLADE-v3 & \scan{} & 87 & 884 & {\scriptsize(10.17$\times$)} & 1{,}687 & {\scriptsize(19.39$\times$)} & 2{,}500 & {\scriptsize(28.74$\times$)} & 3{,}311 & {\scriptsize(38.05$\times$)} \\
 & \bm{} & 78 & 307 & {\scriptsize(\phantom{0}3.95$\times$)} & 572 & {\scriptsize(\phantom{0}7.38$\times$)} & 850 & {\scriptsize(10.95$\times$)} & 1{,}136 & {\scriptsize(14.63$\times$)} \\
\bottomrule
\end{tabular}
\end{table}

A major shift occurs when the index size exceeds the available GPU memory and part of it must be kept in pinned host memory. With SPLADE-v3 on one RTX 4090, this happens at $2^{25}$ (34M) documents, where \bm{}'s latency rises from 91 to 502\,$\mu$s and \scan{}'s from 145 to 1{,}610\,$\mu$s. Because of its additional index structures, \bm{} needs to offload more of the index than \scan{} (7.9 vs.\ 2.6\,GB of postings). Adding a second GPU delays the move to host memory to $2^{26}$ (67M) documents, but coordinating across GPUs adds additional overhead to both methods. Figure~\ref{fig:csize-pro6000} (in Appendix A) shows results on the larger PRO 6000 GPUs (96GB memory, up from 24GB), showing that with enough GPU memory, the same trends hold at larger scales.

To separate the cost of host memory from that of a larger collection, Table~\ref{tab:hostpost} keeps the MS~MARCO collection fixed and varies the share of postings stored in host memory. Every posting read from host memory crosses the PCIe bus, so latency grows steadily with the share. \bm{} degrades more gracefully than \scan{} because it only fetches the blocks it scores.

\begin{figure}[t]
\centering
\includegraphics[width=\linewidth]{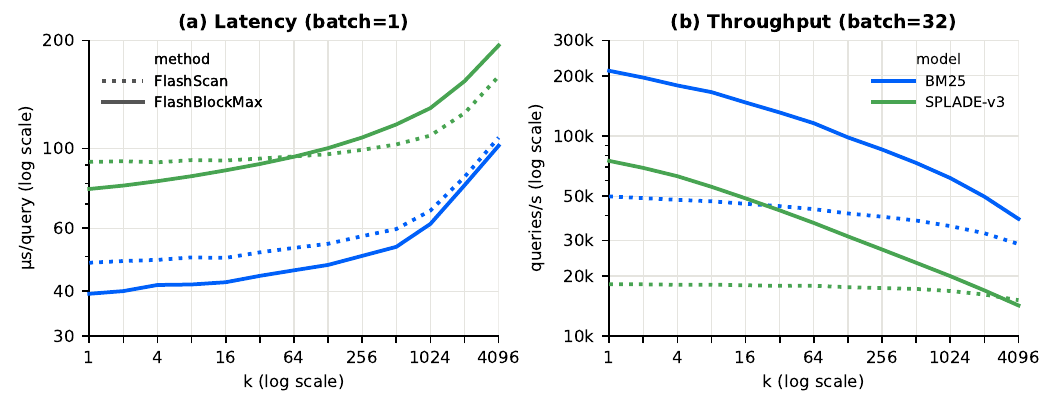}
\vspace{-2em}
\caption{Latency (a) and throughput (b) measurements of \sys{} on MS~MARCO dev when varying the top $k$ results on a single RTX 4090 GPU.}
\label{fig:topk}
\end{figure}

Next, we explore how well \sys{} scales as the number of top-$k$ retrieved documents increases. Figure~\ref{fig:topk} presents these results on MS~MARCO. As expected, as $k$ increases, \sys{} gets slower; since the global threshold $\theta$ is not as tight, more documents need to be published and fewer blocks can be skipped. Despite this, \sys{} remains fast even for large values of $k$: with BM25, \bm{} retrieves the top 1024 documents in 62\,$\mu$s, compared to 39\,$\mu$s for the top 1.

In summary, we find that \sys{} scales well in both collection size and the number of top-$k$ results retrieved. Available GPU memory remains a constraint to scaling to very large collections, though this can be somewhat mitigated by distributing the work across GPUs or by deferring small portions of the index to host memory.

\subsection{How does \sys{}'s performance vary across GPU hardware?}

\begin{table}[!b]
\centering
\caption{\sys{} across GPUs on MS~MARCO dev, on one and two GPUs of the same type. Mean: per query latency at batch size 1 ($\mu$s). QPS: queries per second at batch size 32.}
\label{tab:gpu}
\small
\setlength{\tabcolsep}{3.2pt}
\begin{tabular}{ll rr rr rr rr}
\toprule
& & \multicolumn{4}{c}{BM25} & \multicolumn{4}{c}{SPLADE-v3} \\
\cmidrule(lr){3-6} \cmidrule(lr){7-10}
& & \multicolumn{2}{c}{1$\times$GPU} & \multicolumn{2}{c}{2$\times$GPU} & \multicolumn{2}{c}{1$\times$GPU} & \multicolumn{2}{c}{2$\times$GPU} \\
\cmidrule(lr){3-4} \cmidrule(lr){5-6} \cmidrule(lr){7-8} \cmidrule(lr){9-10}
GPU & Method & Mean$\downarrow$ & QPS$\uparrow$ & Mean$\downarrow$ & QPS$\uparrow$ & Mean$\downarrow$ & QPS$\uparrow$ & Mean$\downarrow$ & QPS$\uparrow$ \\
\midrule
1080 Ti        & \scan{}  & 411 & 2{,}682 & 333 & 4{,}935 & 788 & 1{,}370 & 503 & 2{,}668 \\
(Pascal)       & \bm{}    & \textbf{84} & \textbf{30{,}120} & \textbf{170} & \textbf{35{,}263} & \textbf{167} & \textbf{13{,}438} & \textbf{217} & \textbf{18{,}906} \\
\midrule
TITAN RTX      & \scan{}  & 111 & 12{,}195 & 118 & 19{,}511 & 229 & 5{,}228 & 180 & 9{,}901 \\
(Turing)       & \bm{}    & \textbf{57} & \textbf{50{,}936} & \textbf{92} & \textbf{51{,}575} & \textbf{123} & \textbf{21{,}035} & \textbf{155} & \textbf{29{,}131} \\
\midrule
3090           & \scan{}  & 78 & 23{,}192 & 109 & 35{,}774 & 159 & 9{,}149 & \textbf{145} & 16{,}994 \\
(Ampere)       & \bm{}    & \textbf{51} & \textbf{89{,}179} & \textbf{97} & \textbf{94{,}300} & \textbf{108} & \textbf{37{,}338} & 149 & \textbf{49{,}110} \\
\midrule
A6000          & \scan{}  & 80 & 22{,}877 & 105 & 36{,}123 & 156 & 9{,}076 & \textbf{146} & 16{,}866 \\
(Ampere)       & \bm{}    & \textbf{53} & \textbf{77{,}833} & \textbf{98} & \textbf{78{,}033} & \textbf{112} & \textbf{36{,}126} & 151 & \textbf{48{,}770} \\
\midrule
4090           & \scan{}  & 47 & 47{,}312 & 73 & 66{,}504 & 87 & 18{,}884 & \textbf{92} & 33{,}968 \\
(Ada)          & \bm{}    & \textbf{39} & \textbf{149{,}956} & \textbf{69} & \textbf{86{,}508} & \textbf{78} & \textbf{63{,}272} & 104 & \textbf{64{,}069} \\
\midrule
L40S           & \scan{}  & 48 & 46{,}635 & \textbf{62} & 67{,}738 & 92 & 18{,}241 & \textbf{87} & 32{,}579 \\
(Ada)          & \bm{}    & \textbf{44} & \textbf{167{,}132} & 68 & \textbf{174{,}377} & \textbf{87} & \textbf{52{,}737} & 107 & \textbf{72{,}199} \\
\midrule
H100 NVL       & \scan{}  & 66 & 32{,}079 & \textbf{76} & 54{,}845 & 126 & 12{,}510 & \textbf{111} & 22{,}708 \\
(Hopper)       & \bm{}    & \textbf{56} & \textbf{118{,}773} & 80 & \textbf{137{,}283} & \textbf{114} & \textbf{48{,}798} & 136 & \textbf{62{,}851} \\
\midrule
5090           & \scan{}  & 37 & 66{,}556 & \textbf{41} & 98{,}196 & \textbf{60} & 29{,}028 & \textbf{54} & 52{,}651 \\
(Blackwell)    & \bm{}    & \textbf{35} & \textbf{224{,}872} & 47 & \textbf{261{,}257} & 68 & \textbf{90{,}307} & 79 & \textbf{117{,}317} \\
\midrule
PRO 6000       & \scan{}  & \textbf{36} & 69{,}530 & \textbf{50} & 99{,}596 & \textbf{58} & 30{,}275 & \textbf{60} & 53{,}825 \\
(Blackwell)    & \bm{}    & 37 & \textbf{227{,}129} & 53 & \textbf{239{,}391} & 72 & \textbf{89{,}670} & 86 & \textbf{115{,}467} \\
\bottomrule
\end{tabular}
\end{table}

The experiments so far ran on a single recent consumer GPU, the RTX~4090. We now ask whether \sys{}'s efficiency carries over to other hardware, across age, market segment and architecture. The GPUs we tested are those we had access to; they range from a nearly ten-year-old consumer card (GTX~1080~Ti) to a recent datacenter card (H100~NVL). Table~\ref{tab:gpu} reports these results. As expected, the more modern GPUs, such as the 5090 and PRO 6000, exhibit the fastest retrieval: as low as 35\,$\mu$s latency and up to 261k (when running two GPUs) throughput for BM25. Surprisingly, even older cards remain competitive: the nearly 10-year-old 1080 Ti can still retrieve with a latency as low as 84\,$\mu$s, compared to 560\,$\mu$s for PISA MaxScore (in Table~\ref{tab:baselines}). Adding a second GPU splits each query across both GPUs and merges their results on the host. This raises \bm{}'s latency on every GPU, and its throughput gains are modest (up to 1.4$\times$); on the 4090, its BM25 throughput even drops from 150k to 87k queries/s. \scan{}, which does more work per query, gains 1.4--2.0$\times$ in throughput from the second GPU.

In summary, we find that \sys{} does transfer across GPUs, and can continue to offer efficient retrieval on outdated hardware. These findings suggest that \sys{} can be deployed on hardware that is already widely available.

\section{Software Package}

\sys{} is available through a GitHub repository\footnote{\url{https://github.com/seanmacavaney/flash-retr}} and a PyPI package\footnote{\url{https://pypi.org/project/flash-retr/}}. It implements the PyTerrier Transformer~\cite{DBLP:conf/cikm/MacdonaldTMO21} and Artifact~\cite{DBLP:conf/sigir/MacAvaney25} APIs, making it interoperable with other retrieval methods. The indexes we used in these experiments are available on HuggingFace datasets~\cite{DBLP:conf/emnlp/LhoestMJTPPCDPT21}:

\begin{itemize}
\item \href{https://huggingface.co/datasets/macavaney/msmarco-passage.bm25.flash}{\texttt{macavaney/msmarco-passage.bm25.flash}}
\item \href{https://huggingface.co/datasets/macavaney/msmarco-passage-v2.bm25.flash}{\texttt{macavaney/msmarco-passage-v2.bm25.flash}}
\item \href{https://huggingface.co/datasets/macavaney/msmarco-passage.splade-v3.flash}{\texttt{macavaney/msmarco-passage.splade-v3.flash}}
\item \href{https://huggingface.co/datasets/macavaney/msmarco-passage-v2.splade-v3.flash}{\texttt{macavaney/msmarco-passage-v2.splade-v3.flash}}
\end{itemize}

\section{Conclusions}

Previous attempts at performing sparse retrieval on a GPU have been limited to narrow use cases and proofs-of-concept. In this work, we present, to the best of our knowledge, the first GPU-based retrieval engine that consistently reduces latency and increases throughput compared with the strongest CPU-based engines across several sparse retrieval settings. On a single consumer-grade GPU, \bm{} answers queries over MS~MARCO's 8.8M passages 14--23$\times$ faster than the strongest exact baselines across three sparse models, and it searches 134M MS~MARCO~v2 passages in 64~$\mu$s per query, even with 1.7\,GB of its postings in host memory.

We expect that this is only the start of a new generation of sparse retrieval engines that leverage parallel hardware accelerators. We identified areas for further improvement, especially regarding index offloading to host memory and overheads in multi-GPU environments. We also expect \sys{} to be useful wherever top-$k$ sparse dot products are needed, such as sparse long-context attention or sparse
recommendation systems, though we leave this for future work.

\begin{ack}
This work would not have been possible without helpful discussions with attendees of the SIGIR~2025 ReNeuIR Workshop~\cite{DBLP:conf/sigir/0001FHNP25}. This work was partially supported by the FoReLab and CrossLab  projects (Departments of Excellence) and the NVIDIA Academic Grants Program 2026. 
\end{ack}

\bibliographystyle{plainnat}
\bibliography{blbilo}

\clearpage
\appendix
\section*{Appendix A}

\begin{figure}[h]
\centering
\includegraphics[width=\linewidth]{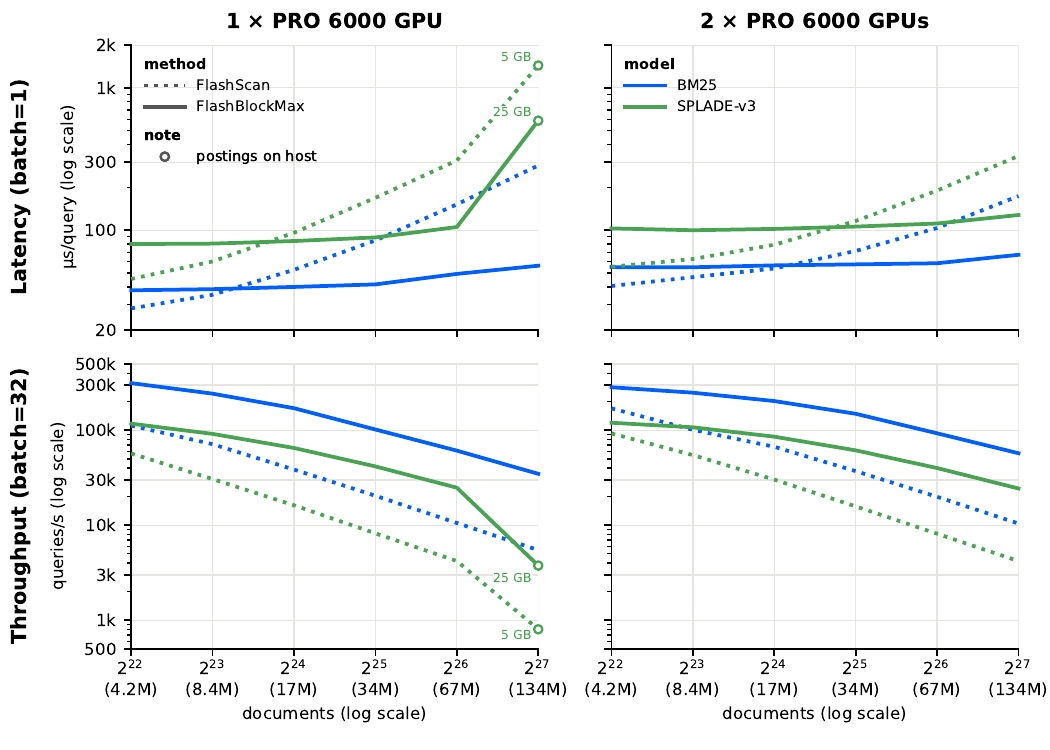}
\vspace{-2em}
\caption{Latency and throughput measurements of \sys{} using MS~MARCO~v2 dev1, varying corpus sizes when running on one or two PRO 6000 GPUs. Circle points indicate that postings are stored partially on the host (system) memory.}
\label{fig:csize-pro6000}
\end{figure}

\end{document}